\documentclass[11pt]{article}
\usepackage[margin= 1in]{geometry}
\IfFileExists{lmodern.sty}{\usepackage[T1]{fontenc}\usepackage{lmodern}}{}
\usepackage{amsmath,amssymb,amsthm,mathtools}
\usepackage{microtype}
\usepackage{enumitem}
\usepackage{titlesec}
\usepackage[colorlinks=true,urlcolor=blue,linkcolor=blue]{hyperref}

\titleformat{\section}{\large\bfseries}{\thesection.}{0.5em}{}
\titlespacing*{\section}{0pt}{9pt plus 2pt}{3pt}
\setlist{itemsep=1pt,topsep=2pt,parsep=0pt}

\titleformat{\subsection}{\normalsize\bfseries}{\thesubsection.}{0.5em}{}
\titlespacing*{\subsection}{0pt}{7pt plus 2pt}{2pt}
\titlespacing*{\paragraph}{0pt}{5pt plus 1pt}{0.5em}
\hypersetup{citecolor=blue,pdftitle={A Simple Walk for Algorithmic Kadison--Singer},pdfauthor={Nikhil Bansal}}

\newtheorem{theorem}{Theorem}
\newtheorem{proposition}[theorem]{Proposition}
\newtheorem{lemma}[theorem]{Lemma}

\newcommand{\C}{\mathbb C}
\newcommand{\R}{\mathbb R}
\newcommand{\eps}{\varepsilon}
\newcommand{\tr}{\operatorname{tr}}
\newcommand{\poly}{\operatorname{poly}}
\newcommand{\norm}[1]{\lVert #1\rVert}
\newcommand{\arxiv}[1]{\href{https://arxiv.org/abs/#1}{arXiv:#1}}

\title{A Simple Walk for Algorithmic Kadison--Singer}
\author{Nikhil Bansal\thanks{University of Michigan. Email: bansaln@umich.edu. Supported in part by NSF award CCF-2504995.}}
\date{}

\begin{document}
\maketitle

\begin{abstract}
\noindent We present a simple deterministic polynomial-time algorithm for the Kadison--Singer problem, found by Astra 6.3 and communicated here by the author. Given vectors $v_1,\dots,v_n$ with $\sum_iv_iv_i^*=I$ and $\norm{v_i}^2\le\eps$, it finds signs $y_i\in\{\pm1\}$ such
that $\norm{\sum_iy_iv_iv_i^*}<5\sqrt\eps$. More generally, it gives a bound of $5\sqrt{\eps\log_2(2r)}$ for matrices of rank $r$. The
algorithm is a walk on fractional colorings, and its analysis only uses basic calculus and a trace argument.
\end{abstract}

\section{Introduction}

We consider the following formulation of the Kadison--Singer problem~\cite{KS59}, which is due to Weaver~\cite{Wea04}. Given
vectors $v_1,\dots,v_n\in\C^d$ satisfying
\begin{equation}\label{eq:weaver}
  \sum_{i=1}^nv_iv_i^*=I\qquad\text{and}\qquad\norm{v_i}^2\le\eps\ \text{ for all } i,
\end{equation}
the goal is to find signs $y_i\in\{\pm1\}$ such that the discrepancy $\norm{\sum_iy_iv_iv_i^*}$ is small. Here $\norm\cdot$ denotes
the operator norm for matrices, and the Euclidean norm for vectors. We refer to~\cite{CT06,MSS15} for the motivation behind this
problem, and its various equivalent forms and applications.

In a breakthrough result, Marcus, Spielman and Srivastava~\cite{MSS15} showed that there always exist signs with discrepancy
$O(\sqrt\eps)$, thus resolving the Kadison--Singer problem. Their proof is non-constructive, and the best known algorithm based on it
takes time $\exp(\widetilde O(n^{1/3}))$~\cite{AOSS18}. Recently, Ezeunala and Jiang~\cite{EJ26}, Kathuria~\cite{Kat26a}, and Song and
Yue~\cite{SY26a} independently gave deterministic polynomial-time algorithms that achieve this bound; see also~\cite{JSS26}. These
algorithms use potentials that are defined as the optimum value of a semidefinite program.

In this note, we present a simpler algorithm and proof, found by Astra 6.3, which is based on an explicit potential. We show the following more general result.

\begin{theorem}\label{thm:main}
Let $A_1,\dots,A_n\in\C^{d\times d}$ be PSD matrices of rank at most $r$ such that
$\sum_i\norm{A_i}A_i\preceq I$. Then, in polynomial time, we can find signs $y_1,\dots,y_n\in\{\pm1\}$ such that $\norm{\sum_{i=1}^ny_iA_i}<5\sqrt{\log_2(2r)}$.
\end{theorem}

Setting $A_i=v_iv_i^*/\sqrt\eps$ gives discrepancy less than $5\sqrt\eps$ for vectors satisfying~\eqref{eq:weaver}. Similarly, if the
$A_i$ have rank at most $r$ and satisfy $\sum_iA_i=I$ and $\norm{A_i}\le\eps$, we get a bound of $5\sqrt{\eps\log_2(2r)}$. This matches
the bounds in~\cite{SY26b,Kat26b} up to constant factors, and the $\sqrt{\log r}$ factor is necessary even for diagonal
matrices~\cite{SY26b}.

If the $A_i$ have rank one, then $\norm{A_i}A_i=A_i^2$, and the condition in Theorem~\ref{thm:main} becomes $\sum_iA_i^2\preceq I$. In
this setting, Kyng, Luh and Song~\cite{KLS20} showed the existence of signs with discrepancy at most $4$.
Our focus here is on simplicity, and we do not try
to optimize the constant $5$.

\section{High-level idea}

Let us first consider the rank one case, where $A_i=v_iv_i^*$ and $\sum_iA_i^2\preceq I$. We start with the fractional coloring $x=0$,
and move $x$ gradually in $[-1,1]^n$ until every coordinate reaches $\pm1$, while keeping $\sum_ix_iA_i$ between the two
\emph{barriers} $\pm5I$. To avoid getting stuck near a barrier, we also maintain a \emph{budget} $b_i\ge0$ for each $i$, to pay for the
future moves of $x_i$, and ensure that at all times
\begin{equation}\label{eq:gap}
  Z_\pm:=5I-\sum_i(b_i\pm x_i)A_i\succ0 .
\end{equation}
\paragraph{The budgets.}
To see how large $b_i$ should be, suppose we perturb $x_i$ by $\pm\delta$ with equal probability, and decrease $b_i$ by $\Delta b_i=O(\delta^2)$. Ignoring lower-order
terms, the expected change in $Z_+^{-1}$ is
\begin{equation}\label{eq:change}
  Z_+^{-1}\bigl(\delta^2A_iZ_+^{-1}A_i-\Delta b_i\,A_i\bigr)Z_+^{-1}=\bigl(\delta^2\tr(A_iZ_+^{-1})-\Delta b_i\bigr)\,Z_+^{-1}A_iZ_+^{-1},
\end{equation}
as $A_i$ has rank one. So to ensure that $Z_+^{-1}$ does not increase in expectation, we need that
$\Delta b_i\ge\delta^2\tr(A_iZ_+^{-1})$, and similarly for $Z_-^{-1}$. This motivates defining the \emph{cost} of $i$ as\footnote{The
costs are similar to the barrier functions of Marcus, Spielman and Srivastava~\cite[Section~5]{MSS15}, which are exactly
$\tr\bigl(A_i(\sum_jz_jA_j)^{-1}\bigr)$ for the polynomial $\det(\sum_jz_jA_j)$ that they start with. However, they work with the expected
characteristic polynomial, while our costs are for the current $x$ and $b$.}
\begin{equation}\label{eq:cost}
  c_i:=c_i^++c_i^-,\qquad\text{where } c_i^\pm:=\tr(A_iZ_\pm^{-1}).
\end{equation}
That is, a budget of $c_i$ suffices per unit of variance. As $x_i$ has variance $1-x_i^2$ left until it reaches $\pm1$, we would like
$b_i$ to be at least $(1-x_i^2)\,c_i$.

\paragraph{The potential.}
If the costs stayed fixed, we could simply set $b_i=(1-x_i^2)\,c_i$. However, $c_i$ can increase even if $x_i$ does not change, as moving
the other coordinates can rotate a top eigenvector of $\sum_jx_jA_j$ towards the range of $A_i$. So the key idea is to let $b_i$ evolve as a
separate variable, and to only require that the \emph{slack}
\begin{equation}\label{eq:slack}
  \sigma_i:=b_i-p(x_i)\,c_i,\qquad\text{where } p(x):=3.1\,(1-x^2)^{2/3},
\end{equation}
stays positive. Here $p(x)\ge1-x^2$, which leaves some room for the costs to change.\footnote{Any $p(x)=\kappa(1-x^2)^a$ with $0<a<1$
works for $\kappa$ large enough, after adjusting the constants. For $a>2/3$, this includes the factor $2$ in~\eqref{eq:motion}.}

To keep the slacks positive, we use the potential
\begin{equation}\label{eq:potential}
  \Phi:=\sum_i\frac1{\sigma_i},
\end{equation}
which blows up if some slack approaches $0$. We show that there is always a move that decreases $\Phi$. Roughly, this is because we have
two variables, $x_i$ and $b_i$, for each slack.

For ease of exposition, we first prove Theorem~\ref{thm:main} for the rank one case.

\section{The rank one case}

\subsection{The algorithm}\label{sec:algorithm}
Let $A_i=v_iv_i^*$ with $v_i\ne0$ and $\sum_iA_i^2\preceq I$. We use the costs, slacks and potential given by~\eqref{eq:cost},
\eqref{eq:slack} and~\eqref{eq:potential}, except that we now set $c_i:=c_i^++c_i^-+1/(250n)$, so that $c_i$ is never too small.

Initially, we set $x_i=0$ and $b_i=\min\{1,\,2.5\norm{A_i}+1/(50n)\}$. We maintain that~\eqref{eq:gap} holds, and that
$0\le b_i\le1-|x_i|$ for each $i$. Whenever $b_i=1-|x_i|$, we round $x_i$ to its nearest sign (breaking ties arbitrarily), set $b_i=0$,
and \emph{freeze} $i$, i.e., we do not update it any more. Until then, we say that $i$ is \emph{alive}. The sum
in~\eqref{eq:potential} is only over the alive coordinates. Let $m$ denote their number.

\paragraph{A step of the walk.}
In each step, we pick velocities $(\dot x,\dot b)\in\R^{2m}$ for the alive coordinates, with unit speed, i.e.,
$\sum_i(\dot x_i^2+\dot b_i^2)=1$. We then move $x$ and $b$, so that the coefficients $b_i\pm x_i$ in $Z_\pm$ change as
\begin{equation}\label{eq:motion}
  b_i(t)\pm x_i(t)=b_i\pm x_i+t\,(\dot b_i\pm\dot x_i)-2t^2c_i\,(\dot b_i\pm\dot x_i)^2,
\end{equation}
for time $t=\delta=1/\poly(n)$, where $b_i$, $x_i$ and $c_i$ on the right are the values at the start of the
step.\footnote{By~\eqref{eq:change}, to pay for a change of $\delta$ in the coefficient $b_i\pm x_i$, it suffices to decrease
it by $c_i\delta^2$. The extra factor of $2$ is due to the term $2\dot c_j^2/c_j$ in Lemma~\ref{lem:slack}.} We stop the step earlier
if some coordinate needs to be frozen. Unless stated otherwise, dots denote derivatives with respect to $t$ at the start of the step.

The velocities are given by the following proposition, which is the main step in the proof.
\begin{proposition}\label{prop:direction}
Suppose that~\eqref{eq:gap} holds, and that $\sigma_i>0$ and $b_i\le1-|x_i|$ for each alive $i$. Then, in polynomial time, we can find
velocities with unit speed such that (i) $\dot\sigma_i=0$ for each alive $i$, and (ii) $\ddot\Phi\le-\Omega(1/n)$.
\end{proposition}

As $\dot\sigma_i=0$ for each alive $i$, we have $\dot\Phi=0$. So for $\delta$ small enough, $\Phi$ decreases in each step,
which keeps the slacks positive. As $\Phi>0$, this cannot continue forever, and so each $i$ is eventually frozen.

\subsection{The analysis}\label{sec:analysis}

\paragraph{Initialization and freezing.}
As $\sum_iA_i^2\preceq I$, we have $\norm{A_i}\le1$, and so initially $\sum_ib_iA_i\preceq2.52I$. Thus $Z_\pm\succeq2.48I$, and
\[
  p(0)\,c_i\le3.1\,(2\norm{A_i}/2.48+1/(250n))=2.5\norm{A_i}+3.1/(250n) .
\]
So $\sigma_i\ge\Omega(1/n)$ for each $i$, unless $b_i=1$, in
which case $i$ is frozen right away. So $\Phi\le O(n^2)$.

When $i$ is frozen, $x_i$ changes by exactly the old value of $b_i$, and so neither $b_i+x_i$ nor $b_i-x_i$ increases.
So~\eqref{eq:gap} continues to hold, and the other costs do not increase. In particular, $\Phi$ does not increase. Once all the
coordinates are frozen, we have $x\in\{\pm1\}^n$ and $b=0$, and~\eqref{eq:gap} gives that $\norm{\sum_ix_iA_i}<5$, as desired.

\paragraph{Proof of Proposition~\ref{prop:direction}.}
Let $V\subseteq\R^{2m}$ be the subspace of velocities with $\dot\sigma_i=0$ for each alive $i$, which has dimension at least $m$. Let
$p_i:=p(x_i)$. As $\sigma_i>0$, we have $p_ic_i<b_i\le1-|x_i|\le1-x_i^2\le p_i/3.1$, and hence
\begin{equation}\label{eq:small}
  c_i<1/3\qquad\text{and}\qquad p_ic_i^2<1/3 .
\end{equation}
The next lemma bounds $\ddot\Phi$ in terms of how the costs change.

\begin{lemma}\label{lem:slack}
For all velocities in $V$, we have
\begin{equation}\label{eq:second}
  \ddot\Phi\le-\Omega(1/n)\sum_{j\text{ alive}}(\dot x_j^2+\dot b_j^2)+\sum_{j\text{ alive}}\frac{p_j}{\sigma_j^2}\bigl(\ddot c_j+2\dot c_j^2/c_j\bigr).
\end{equation}
\end{lemma}
The next lemma shows that the second term in~\eqref{eq:second} can always be made at most $0$.
\begin{lemma}\label{lem:costs}
Let $\mu_j>0$ for each alive $j$. In polynomial time, we can find nonzero $(\dot x,\dot b)\in V$ such that
\begin{equation}\label{eq:costsum}
  \sum_{j\text{ alive}}\mu_j\bigl(\ddot c_j+2\dot c_j^2/c_j\bigr)\le0 .
\end{equation}
\end{lemma}
Proposition~\ref{prop:direction} follows by applying Lemma~\ref{lem:costs} with $\mu_j=p_j/\sigma_j^2$, and scaling the velocities
so that $\sum_i(\dot x_i^2+\dot b_i^2)=1$.

\begin{proof}[Proof of Lemma~\ref{lem:slack}]
As $\dot\sigma_j=0$ for each alive $j$, we have $\ddot\Phi=-\sum_j\ddot\sigma_j/\sigma_j^2$. We drop the index $j$, and let $u:=1-x^2$. We
claim that
\begin{equation}\label{eq:identity}
  \ddot\sigma+p\Bigl(\ddot c+\frac{2\dot c^2}c\Bigr)=4c\Bigl(\frac p{3u}-1\Bigr)\dot x^2+\frac43\,c\Bigl(1-\frac83\,pc^2\Bigr)\dot b^2+2pc\Bigl(\frac{\dot b}{pc}-\frac{\dot u}u-\frac43\,c\,\dot b\Bigr)^2 .
\end{equation}
As $p\ge3.1u$, and $pc^2<1/3$ by~\eqref{eq:small}, the right hand side is $\Omega\bigl(c\,(\dot x^2+\dot b^2)\bigr)$. This gives the lemma,
as $c\ge1/(250n)$ and $\sigma<1$.

To show~\eqref{eq:identity}, note that $\log c=\log(pc)-\frac23\log u-\log3.1$. As $pc=b-\sigma$ and $\dot\sigma=0$, the first two
derivatives of $pc$ are $\dot b$ and $\ddot b-\ddot\sigma$. So differentiating $\log c$ twice, and multiplying by $pc$, we get
\[
  \ddot\sigma+p\Bigl(\ddot c+\frac{2\dot c^2}c\Bigr)=\ddot b-\frac{2pc}{3u}\,\ddot u+2pc\Bigl(\frac{\dot b}{pc}-\frac{\dot u}u\Bigr)^2 .
\]
By~\eqref{eq:motion}, we have $\ddot b=-4c(\dot x^2+\dot b^2)$ and $\ddot x=-8c\,\dot x\dot b$, and so
$\ddot u=-2\dot x^2-2x\ddot x=-2\dot x^2-8c\,\dot u\dot b$. Plugging these in gives~\eqref{eq:identity}.
\end{proof}

\begin{proof}[Proof of Lemma~\ref{lem:costs}]
As $\dot c_j=\dot c_j^++\dot c_j^-$ and $c_j\ge c_j^++c_j^-$, by Cauchy--Schwarz we have
$\dot c_j^2/c_j\le(\dot c_j^+)^2/c_j^++(\dot c_j^-)^2/c_j^-$, and hence
\[
  \ddot c_j+2\dot c_j^2/c_j\le\sum_\pm\bigl(\ddot c_j^\pm+2(\dot c_j^\pm)^2/c_j^\pm\bigr).
\]
Fix a sign, and write $Z$ for $Z_\pm$. As $c_j^\pm=\tr(A_jZ^{-1})$, we have
\[
  \dot c_j^\pm=-\tr(A_jZ^{-1}\dot ZZ^{-1})\qquad\text{and}\qquad
  \ddot c_j^\pm=2\tr(A_jZ^{-1}\dot ZZ^{-1}\dot ZZ^{-1})-\tr(A_jZ^{-1}\ddot ZZ^{-1}).
\]
As $A_j=v_jv_j^*$, by Cauchy--Schwarz applied to the vectors $Z^{-1/2}v_j$ and $Z^{-1/2}\dot ZZ^{-1}v_j$, we have
$(\dot c_j^\pm)^2\le c_j^\pm\,\tr(A_jZ^{-1}\dot ZZ^{-1}\dot ZZ^{-1})$, and hence
\begin{equation}\label{eq:matrix}
  \ddot c_j^\pm+2(\dot c_j^\pm)^2/c_j^\pm\le\tr\bigl(Z^{-1}A_jZ^{-1}(4\dot ZZ^{-1}\dot Z-\ddot Z)\bigr).
\end{equation}

\emph{Two quadratic forms.} By~\eqref{eq:gap} and~\eqref{eq:motion}, we have
$\dot Z_\pm=-\sum_i(\dot b_i\pm\dot x_i)A_i$ and $\ddot Z_\pm=4\sum_ic_i\,(\dot b_i\pm\dot x_i)^2A_i$.
Let $W_\pm:=\sum_j\mu_j\,Z_\pm^{-1}A_jZ_\pm^{-1}$. By~\eqref{eq:matrix}, the sum in~\eqref{eq:costsum} is at most $4(Q-D)$, where
\begin{equation}\label{eq:forms}
  Q=\sum_\pm\tr\bigl(W_\pm\dot Z_\pm Z_\pm^{-1}\dot Z_\pm\bigr)\qquad\text{and}\qquad D=\sum_{i,\pm}c_i\tr(W_\pm A_i)\,(\dot b_i\pm\dot x_i)^2 .
\end{equation}
So it suffices to find nonzero velocities in $V$ with $Q\le D$.

\emph{The trace argument.} Note that $Q$ and $D$ are quadratic forms in the $2m$ variables $y_{i,\pm}:=\dot b_i\pm\dot x_i$. Let us also write $Q$ and $D$ for the corresponding $2m\times2m$ matrices. Then $Q\succeq0$, and
$D$ is diagonal with entries $c_i\tr(W_\pm A_i)$, which are positive as $\tr(W_\pm A_i)\ge\mu_i(c_i^\pm)^2$. As
$A_iZ_\pm^{-1}A_i=c_i^\pm A_i$, the corresponding diagonal entries of $Q$ are
$\tr(W_\pm A_iZ_\pm^{-1}A_i)=c_i^\pm\tr(W_\pm A_i)$. As $c_i^++c_i^-<c_i$, this gives
\begin{equation}\label{eq:trace}
  \tr\bigl(D^{-1/2}QD^{-1/2}\bigr)=\sum_{i\text{ alive}}\frac{c_i^++c_i^-}{c_i}<m .
\end{equation}
As $D^{-1/2}QD^{-1/2}\succeq0$, it has fewer than $m$ eigenvalues that are at least $1$. So there is a subspace of dimension more than $m$,
on which $Q<D$ for all nonzero velocities. As $V$ has dimension at least $m$, it intersects this subspace in a nonzero vector.
\end{proof}

\paragraph{The step size.}
We now show that some $\delta=1/\poly(n)$ suffices. Consider the start of a step. As $\Phi\le O(n^2)$, for each alive $i$ we have
$1-|x_i|\ge b_i>\sigma_i\ge1/\Phi\ge\Omega(1/n^2)$. Moreover, by Cauchy--Schwarz and~\eqref{eq:small}, we have
$A_i\preceq c_i^\pm Z_\pm\preceq Z_\pm$. As the velocities have unit speed, $Z_\pm$ only changes by a constant factor during the step, and
the first three derivatives of $b_i$, $p(x_i)$ and $c_i$ are bounded by $\poly(n)$. So $\sigma_i\ge\Omega(1/n^2)$ during the step, and the
first three derivatives of $\Phi$ are also bounded by $\poly(n)$. Thus $\ddot\Phi$ changes by at most $\delta\poly(n)$, and stays at most
$-\Omega(1/n)$.

So $\Phi$ never increases, and each step of length $\delta$ decreases it by $\Omega(\delta^2/n)$. As $0<\Phi\le O(n^2)$, there are at most
$\poly(n)$ such steps. Any shorter step ends with $b_i=1-|x_i|$ for some alive $i$, which is then frozen, and so there are at most $n$
such steps. Thus there are $\poly(n)$ steps overall.

\section{Higher rank}

We now consider matrices $A_i\ne0$ of rank at most $r$ with $\sum_i\norm{A_i}A_i\preceq I$. The algorithm is the same as before, except
that we use a different barrier and different costs.

\paragraph{The algorithm.}
The barriers are now $\pm5L\,I$, where $L\ge1$ is specified below, and instead of~\eqref{eq:gap} we maintain
\begin{equation}\label{eq:gapL}
  Z_\pm:=5L\,I-\sum_i(b_i\pm x_i)A_i\succ0.
\end{equation}
To define the costs, note that for rank one, $c_i^\pm$ in~\eqref{eq:cost} is the smallest $c$ such that
$A_iZ_\pm^{-1}A_i\preceq c\,A_i$. In general, this is the operator norm of $A_i^{1/2}Z_\pm^{-1}A_i^{1/2}$. As this is not smooth, following
Song and Yue~\cite{SY26b}, we approximate it by the Schatten norm $\norm M_q=(\tr M^q)^{1/q}$, and define
\begin{equation}\label{eq:costr}
  c_i^\pm:=\eta\,\norm{A_i^{1/2}Z_\pm^{-1}A_i^{1/2}}_q,\qquad\text{where } q=\max\{3,\lceil\log_2r\rceil\}\ \text{ and }\ \eta=(q+1)/4 .
\end{equation}
Here $\eta$ accounts for the larger curvature of the Schatten norm. We again set $c_i=c_i^++c_i^-+1/(250n)$, and define the slacks and the
potential by~\eqref{eq:slack} and~\eqref{eq:potential}. We start with $x_i=0$ and $b_i=\min\{1,2.5L\norm{A_i}+1/(50n)\}$, freeze as in
Section~\ref{sec:algorithm}, and move according to~\eqref{eq:motion} using the velocities in Proposition~\ref{prop:direction}.

As $\norm M_q\le r^{1/q}\norm M$ for matrices of rank at most $r$, the costs in~\eqref{eq:costr} can be larger by a factor of
$\eta\,r^{1/q}$ than for rank one. To balance this, we set $L=(\eta\,r^{1/q})^{1/2}$. Note that $\eta=L=1$ for $r=1$.

At the end, \eqref{eq:gapL} gives that $\norm{\sum_ix_iA_i}<5L$. This gives Theorem~\ref{thm:main}, as $L^2\le1+\log_2r=\log_2(2r)$.

\paragraph{The analysis.}
We only describe what changes from Section~\ref{sec:analysis}.

\paragraph{Initialization and freezing.}
Initially, we have $Z_\pm\succeq2.48L\,I$, and so $c_i^\pm\le\eta\,r^{1/q}\norm{A_i}/(2.48L)=L\norm{A_i}/2.48$. As in
Section~\ref{sec:analysis}, this gives that $\sigma_i\ge\Omega(1/n)$ for each alive $i$, and $\Phi\le O(n^2)$. Moreover, the costs do not
increase when a coordinate is frozen, as the Schatten norm is monotone.

\paragraph{Proof of Proposition~\ref{prop:direction}.}
Lemma~\ref{lem:slack} still holds, as its proof does not use how the costs are defined. For Lemma~\ref{lem:costs}, instead
of~\eqref{eq:matrix} we use the following.

\begin{lemma}\label{lem:schatten}
For each alive $j$ and sign, there is a PSD matrix $W_j^\pm$ with $\tr(W_j^\pm A_j)>0$ such that
\begin{equation}\label{eq:schatten}
  \ddot c_j^\pm+2(\dot c_j^\pm)^2/c_j^\pm\le\tr\bigl(W_j^\pm(4\eta\,\dot Z_\pm Z_\pm^{-1}\dot Z_\pm-\ddot Z_\pm)\bigr).
\end{equation}
\end{lemma}

Given this, the proof of Lemma~\ref{lem:costs} goes through with $W_\pm:=\sum_j\mu_j\,W_j^\pm$ in~\eqref{eq:forms}. Indeed, the sum
in~\eqref{eq:costsum} is now at most $4(\eta\,Q-D)$, and the diagonal entries of $D$ are positive as $\tr(W_i^\pm A_i)>0$. Moreover, as
$\eta\,A_iZ_\pm^{-1}A_i\preceq c_i^\pm A_i$, the diagonal entries of $\eta\,Q$ are at most $c_i^\pm\tr(W_\pm A_i)$. So the trace
in~\eqref{eq:trace} is again less than $m$ with $\eta\,Q$ instead of $Q$, and we get nonzero velocities in $V$ with $\eta\,Q<D$.

\begin{proof}[Proof of Lemma~\ref{lem:schatten}]
Fix a sign, and write $Z$ for $Z_\pm$. Let
\[
  M=Z^{-1/2}A_jZ^{-1/2},\qquad X=Z^{-1/2}\dot ZZ^{-1/2},\qquad Y=Z^{-1/2}\ddot ZZ^{-1/2},
\]
and $T=\tr M^q$. Then $c_j^\pm=\eta\,T^{1/q}$ by~\eqref{eq:costr}, as $M$ has the same nonzero eigenvalues as $A_j^{1/2}Z^{-1}A_j^{1/2}$.
Differentiating the inverse gives $\dot T=-q\,\tr(M^qX)$ and
\[
  \ddot T=q\sum_{k=0}^q\tr(M^kXM^{q-k}X)-q\,\tr(M^qY)\le q\,\tr\bigl(M^q(4\eta X^2-Y)\bigr).
\]
Here we used that each of the $q+1=4\eta$ terms in the sum is at most $\tr(M^qX^2)$, by weighted AM--GM in an eigenbasis of $M$. As
$q\ge3$, this gives
\[
  \ddot c_j^\pm+\frac{2(\dot c_j^\pm)^2}{c_j^\pm}=\frac{c_j^\pm}q\Bigl(\frac{\ddot T}T-\frac{q-3}q\,\frac{\dot T^2}{T^2}\Bigr)
  \le\frac{c_j^\pm}T\,\tr\bigl(M^q(4\eta X^2-Y)\bigr).
\]
This gives~\eqref{eq:schatten} with $W_j^\pm=(c_j^\pm/T)\,Z^{-1/2}M^qZ^{-1/2}$. Moreover, as $M\ne0$, we have
$\tr(W_j^\pm A_j)=(c_j^\pm/T)\tr(M^{q+1})>0$.
\end{proof}

\paragraph{The step size.}
As $\eta\ge1$, \eqref{eq:small} still gives $A_i\preceq c_i^\pm Z_\pm\preceq Z_\pm$, and so the first three derivatives of
$U=A_i^{1/2}Z_\pm^{-1}A_i^{1/2}$ have norm at most $\poly(n)\norm U$. As $\norm U^q\le\tr U^q$, the first three derivatives of
$c_i^\pm=\eta(\tr U^q)^{1/q}$ are at most $\poly(n,r)\,c_i^\pm$. The rest of the argument is the same, with $\delta=1/\poly(n,r)$. This
proves Theorem~\ref{thm:main}.

\end{document}